\documentclass[aps,prd,twocolumn,superscriptaddress]{revtex4-1}

\usepackage{graphicx}
\usepackage{amsmath,amssymb,bm}
\usepackage{multirow}
\usepackage{hyperref}
\usepackage{physics}
\usepackage{booktabs}

\hypersetup{colorlinks=true,linkcolor=blue,citecolor=blue,urlcolor=blue}
\newcommand{\orcid}[1]{%
  \href{https://orcid.org/#1}{%
    \includegraphics[height=2ex, keepaspectratio]{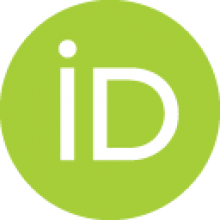}%
  }%
}

\begin{document}

\title{Large Language Models in Fast Radio Burst Cosmology: A Multi-Agent Search for Dispersion Measure Distributions}

\author{Tian-Yang Sun\orcid{0009-0002-5109-6420}}
\email{suntianyang@stumail.neu.edu.cn}
\affiliation{Liaoning Key Laboratory of Cosmology and Astrophysics, College of Sciences, Northeastern University, Shenyang 110819, China}

\author{Ji-Guo Zhang\orcid{0009-0004-5607-9181}}
\email{zhangjiguo@stumail.neu.edu.cn}
\affiliation{Liaoning Key Laboratory of Cosmology and Astrophysics, College of Sciences, Northeastern University, Shenyang 110819, China}

\author{Wan-Peng Sun\orcid{0000-0001-5950-7170}}
\email{sunwp@mails.neu.edu.cn}
\affiliation{Liaoning Key Laboratory of Cosmology and Astrophysics, College of Sciences, Northeastern University, Shenyang 110819, China}

\author{Tian-Nuo Li\orcid{0009-0004-6982-4021}}
\email{litiannuo@ucas.ac.cn}
\affiliation{School of Fundamental Physics and Mathematical Sciences, Hangzhou Institute for Advanced Study, UCAS, Hangzhou 310024, China}
\affiliation{Liaoning Key Laboratory of Cosmology and Astrophysics, College of Sciences, Northeastern University, Shenyang 110819, China}

\author{\\He Wang}
\thanks{Corresponding author}
\email{hewang@ucas.ac.cn}
\affiliation{International Centre for Theoretical Physics Asia-Pacific, University of Chinese Academy of Sciences, Beijing 100190, China}
\affiliation{Taiji Laboratory for Gravitational Wave Universe (Beijing/Hangzhou), University of Chinese Academy of Sciences, Beijing 100190, China}

\author{Jing-Fei Zhang\orcid{0000-0002-3512-2804}}
\email{jfzhang@mail.neu.edu.cn}
\affiliation{Liaoning Key Laboratory of Cosmology and Astrophysics, College of Sciences, Northeastern University, Shenyang 110819, China}

\author{Xin Zhang\orcid{0000-0002-6029-1933}}
\thanks{Corresponding author}
\email{zhangxin@neu.edu.cn}
\affiliation{Liaoning Key Laboratory of Cosmology and Astrophysics, College of Sciences, Northeastern University, Shenyang 110819, China}
\affiliation{MOE Key Laboratory of Data Analytics and Optimization for Smart Industry, Northeastern University, Shenyang 110819, China}
\affiliation{National Frontiers Science Center for Industrial Intelligence and Systems Optimization, Northeastern University, Shenyang 110819, China}

\begin{abstract}
Fast radio bursts probe cosmic baryons through their dispersion measures, but the inference depends on models of the free-electron columns in host galaxies and the intergalactic medium. Standard analyses prescribe the functional forms of these contributions, but how best to model their dispersion measures remains an open question. We use a multi-agent framework based on large language models to search for models beyond those prescribed forms. One proposes equations informed by the literature, and the other checks their physical interpretation and suggests revisions. Fits to the burst catalogue guide subsequent proposals. For 120 localized bursts, replacing the intergalactic distribution in the IllustrisTNG-calibrated reference with a redshift-dependent asymmetric distribution increases the log evidence by $7.69\pm0.13$. With that intergalactic distribution, allowing an asymmetric host distribution raises the log evidence by a further $0.99\pm0.14$. By turning physical reasoning into mathematical models that can be tested against observations, large language models open a new avenue for data-driven model discovery in astrophysics.
\end{abstract}
\maketitle

\section{Introduction}
\label{sec:introduction}

Fast radio bursts (FRBs) are radio transients lasting a few milliseconds \cite{Thornton:2013iua,Spitler:2014fla,Petroff:2014taa,CHIMEFRB:2021srp,Spitler:2016dmz,Bannister:2017sie,Bochenek:2020zxn}. When a radio signal propagates through matter containing free electrons, lower-frequency radiation arrives later than higher-frequency radiation. The dispersion measure (DM) inferred from this delay reflects the free-electron column density along the propagation path \cite{Lorimer:2007qn,Petroff:2019tty,Cordes:2019cmq,Xiao:2021omr,Bailes:2022pxa,Ravi:2016kfj}. As the number of localized FRBs increases \cite{Rajwade:2022zkj,Ryder:2022qpg,Marcote:2017wan,Bhardwaj:2021hgc,Kirsten:2021llv,Shah:2024ywp}, host-galaxy associations and redshift measurements make the DM-redshift relation a direct probe of ionized cosmic baryons \cite{Chatterjee:2017dqg,Tendulkar:2017vuq,Bannister:2019iju,Ravi:2019alc,DeepSynopticArrayTeam:2022rbq,Shannon:2024pbu,Eftekhari:2017tbx,Aggarwal:2021krc,Marcote:2020ljw,Law:2020cnm}. This relation enables a census of cosmic baryons \cite{Ioka:2003fr,Inoue:2003ga,McQuinn:2013tmc,Yang:2016zbm,Li:2019klc,Macquart:2020lln,Yang:2022ftm,Connor:2024mjg,Zhang:2025yhi,Liu:2025fdf,Zhai:2026qvh}. It also provides a probe of late-time expansion \cite{Zhou:2014yta,Walters:2017afr,Zhao:2020ole,Hagstotz:2021jzu,James:2022dcx,Wu:2021jyk,Qiu:2021cww,Zhao:2022bpd,Fortunato:2023deh,Zhang:2023gye,Wei:2023avr,Gao:2025fcr}, complementary to conventional distance measurements \cite{Wang:2025ugc,Wu:2026mox,Zhang:2026axl,Wu:2022dgy,Liu:2022bmn,Gao:2023izj,Zhang:2024rra,Fortunato:2025qxc,Wang:2026clq}. For comprehensive reviews of FRB physics and their cosmological applications, see, e.g., Refs.~\cite{Zhang:2022uzl,Wu:2024iyu,Wang:2026tgi}.

Interpreting the DM-redshift relation requires separating several contributions to the measured DM. After subtracting the Milky Way disk contribution, the excess DM still contains contributions from the Milky Way halo, the FRB host environment and the intergalactic medium (IGM) \cite{Ravi:2018ose,Kumar:2019qhc,Cordes:2021qbo}. Host-galaxy properties, source positions and local environments affect the host DM distribution \cite{Masui:2015kmb,Michilli:2018zec,Margalit:2018dlt,Ravi:2021kqk,Anna-Thomas:2022yvr}. Existing models use lognormal forms or distributions derived from simulated host environments \cite{Zhang:2020mgq,Jaroszynski:2020kqy,Mo:2022qxz,Gordon:2023cgw,Orr:2024ucd,Acharya:2024idh,Bhandari:2021pvj,Sharma:2024fsq,Zhang:2023pqs,Acharya:2025ubt,Kovacs:2024jka,Sang:2025mti}. Cosmic large-scale structure produces sightline-to-sightline scatter in the IGM contribution at fixed redshift \cite{McQuinn:2013tmc,Dolag:2014bca,Batten:2020pdh,Walker:2023dco,Khrykin:2024lmd,Jaroszynski:2018vgh,Pol:2019cfk,Reischke:2023blu,Reischke:2025srr}. The scatter in the DM-redshift relation can also constrain how baryonic feedback redistributes gas \cite{Sharma:2026qxh}. Galactic foregrounds and sample selection further affect the observed distribution \cite{Hackstein:2020mxc,Hackstein:2021vkm,Lee:2021ppm,Cook:2023grs,James:2021jbo,Bhardwaj:2024lrs,McGregor:2026vvd,Macquart:2018jlq,Arcus:2020orm,Shin:2022crt,Sharma:2025lql,Wang:2026tco,CHIMEFRB:2018mlh,Macquart:2017tok,Pleunis:2021qow,Zhang:2018csb}. FRB cosmology therefore depends both on the mean DM-redshift relation and on the distributions of the individual DM contributions.

Models of intergalactic DM include analytic descriptions of the scatter, distributions calibrated on hydrodynamical simulations, and lognormal models tied to the predicted mean and variance \cite{Zhang:2020xoc,Takahashi:2020wke,Baptista:2023uqu,Sharma:2025lgt,Konietzka:2025kdr,Wang:2026xch}. Cosmological inferences can depend on the choice of distribution \cite{Lemos:2026snc,Xu:2025ddk,Jia:2025kvp,Zhuge:2025urk}. The difficulty is that an FRB yields a total DM: different host and IGM distributions can predict similar totals at the same redshift \cite{Yang:2024vqq}. Comparing alternatives therefore requires explicit predictions for the observed DM distribution under the same foreground and cosmological assumptions.

Large language models (LLMs) provide a way to explore the functional form of an equation. They can use physical arguments from the literature and the fits of earlier equations to propose the next expression to test \cite{DBLP:journals/nature/RomeraParedesBNBKDREWFKF24,DBLP:journals/corr/abs-2602-08253,Li:2026dhl}. Related approaches have been applied to scientific reasoning and equation discovery \cite{DBLP:journals/nature/BoikoMKG23,Laverick:2024fyh,Alexander:2026fhe,DBLP:conf/iclr/ShojaeeMGFR25,Virgolin:2026bgm,DBLP:journals/corr/abs-2607-17540,Bom:2026oss}. In our previous work \cite{sun_2026_25001108}, the LLM proposed either an equation of state or a dark-energy density history, and fits to cosmological data guided the choice of subsequent proposals. For FRBs, however, a good fit to the total DM does not by itself establish that a proposed equation describes the physical effect that motivated it.

In this work, we use a multi-agent framework to explore alternative FRB likelihoods. The proposal agent uses the FRB literature to propose a host or IGM distribution. The physics-review agent checks the physical effects of the equation and suggests revisions when the interpretation and the equation disagree. Catalogue fits guide the search. We then use Bayesian evidence and posterior predictions to compare the selected distributions and their implications for cosmological inference.

The rest of this paper is organized as follows. Section~\ref{sec:method} introduces the FRB catalogue, the LLM-assisted search and the model evaluation procedure. Section~\ref{sec:results} presents the candidate equations, compares their Bayesian evidence, DM predictions and cosmological constraints, and tests the robustness of the search using simulated catalogues. Section~\ref{sec:conclusion} summarizes the implications for FRB cosmology.

\begin{figure*}[!tbp]
\centering
\includegraphics[width=\textwidth]{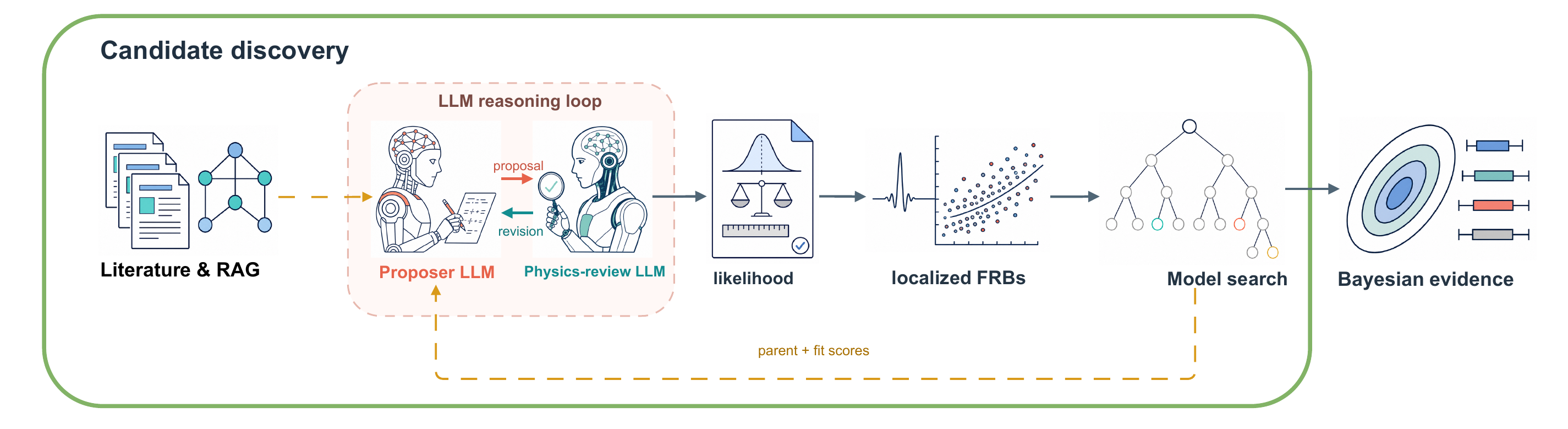}
\caption{
Multi-agent search for host and intergalactic dispersion measure distributions. The proposal agent uses literature passages, the parent model and the search history to propose an equation. The physics-review agent checks the proposed equation and returns comments for revision. The eligible model with the lowest Bayesian information criterion is selected as the next parent. After the search, we compute and compare the Bayesian evidence for the selected models.
}
\label{fig:workflow}
\end{figure*}

\section{Data and methods}
\label{sec:method}

\subsection{FRB catalogue and reference likelihoods}
\label{subsec:frb_likelihood}

We use the 120 localized bursts listed in Table~4 of Ref.~\cite{Zhang:2026axl}. The catalogue applies the cuts $\mathrm{DM}_{\rm E}>80\,\mathrm{pc\,cm^{-3}}$ and $\mathrm{DM}_{\rm MW}/\mathrm{DM}_{\rm obs}\leq0.4$, where $\mathrm{DM}_{\rm E}=\mathrm{DM}_{\rm obs}-\mathrm{DM}_{\rm MW}$. We take the observed DM and the NE2001 estimate of the Milky Way disk contribution \cite{Cordes:2002wz,Cordes:2003ik} directly from that table.

We decompose the excess DM into three contributions \cite{Macquart:2020lln,Zhang:2026axl,Sun:2026kbe},
\begin{equation}
 \mathrm{DM}_{\rm E}{}_{i}=\mathrm{DM}_{\rm IGM}{}_{i}+\mathrm{DM}_{\rm halo}{}_{i}
 +\frac{\mathrm{DM}_{\rm host}{}_{i}}{1+z_i},
 \label{eq:dm_decomposition}
\end{equation}
where $\mathrm{DM}_{\rm host}$ is defined in the source frame and contributes to the observed excess DM with the dilution factor $(1+z_i)^{-1}$.

The observable for each burst is its total excess DM. Integrating over the possible host and Galactic halo contributions gives the conditional single-event likelihood for model $M$ \cite{Zhang:2025wif},
\begin{align}
 p_M(\mathrm{DM}_{\rm E}{}_{i}|z_i,\bm\theta_M)
 &=\int \mathrm{d}h\,p_{\rm halo}(h)
 \int \mathrm{d}s\nonumber\\
 &\quad\times p_{{\rm host},M}(s|z_i,\bm\phi_M)\nonumber\\
 &\quad\times p_{{\rm IGM},M}(r_i|z_i,\bm\psi_M),
 \label{eq:event_likelihood}
\end{align}
where $s$ and $h$ denote the source-frame host DM and the Milky Way halo DM, respectively. The residual is $r_i=\mathrm{DM}_{\rm E}{}_{i}-h-s/(1+z_i)$, and $\bm\phi_M$ and $\bm\psi_M$ contain the host and IGM parameters. The vector $\bm\theta_M$ collects all fitted parameters.

At fixed redshifts and shared model parameters, we treat each burst as one independent likelihood term, including separate bursts from the same repeating source \cite{CHIMEFRB:2025ggb}. The catalogue likelihood is
\begin{equation}
 \mathcal L_M(\bm\theta_M)=\prod_{i=1}^{N}
 p_M(\mathrm{DM}_{\rm E}{}_{i}|z_i,\bm\theta_M),
 \label{eq:catalogue_likelihood}
\end{equation}
where $N=120$.

The cosmological dependence enters the likelihood through the mean IGM contribution \cite{Deng:2013aga,Gao:2014iva,Macquart:2020lln,Li:2025qvl}. We use the standard flat-$\Lambda$CDM relation, adopting the expansion function $E(z)=[\Omega_{\rm m}(1+z)^3+1-\Omega_{\rm m}]^{1/2}$ and free-electron fraction $\chi_e=7/8$. Its normalization is proportional to $\Omega_{\rm b} H_0f_{\rm IGM}$ \cite{Wu:2020jmx,Li:2020qei,Wei:2019uhh,Qiang:2020vta,Wang:2022ami}.

The Galactic foreground comprises disk and halo contributions, whose uncertainties are discussed in Refs.~\cite{Hackstein:2020mxc,Cook:2023grs,Yamasaki:2019htx,DeepSynopticArrayTeam:2023suu}. All models use the same Gaussian halo DM distribution, with mean $65\,\mathrm{pc\,cm^{-3}}$ and standard deviation $15\,\mathrm{pc\,cm^{-3}}$, truncated to $[30,100]\,\mathrm{pc\,cm^{-3}}$. We fix the disk estimate and halo-distribution parameters while integrating over halo DM in Eq.~(\ref{eq:event_likelihood}).

The search starts from two reference likelihoods that share the same analytic form for the IGM distribution and the same single lognormal host distribution, with source-frame median $\mu_{\rm h}$ and logarithmic width $\sigma_{\rm h}$. They differ in how the IGM parameters are set. In the IllustrisTNG reference, we evaluate $C_0(z)$ and $\sigma_{\rm DM}(z)$ using splines through the values tabulated in Ref.~\cite{Zhang:2020xoc}, extrapolating below the lowest tabulated redshift, $z=0.1$. In the analytic IGM reference, we adopt the cosmic DM scatter relation $\sigma_{\rm DM}=F_{\rm sc}z^{-1/2}$ from Ref.~\cite{Macquart:2020lln}. We fit $F_{\rm sc}$ to the catalogue and determine $C_0$ from the corresponding $\sigma_{\rm DM}$. This introduces one additional fitted parameter. Here $F_{\rm sc}$ controls the scatter between sightlines, while $f_{\rm IGM}$ is the baryon fraction in the IGM.

All LLM candidates use the same DM decomposition and single-event likelihood, modifying the functional form of $p_{\rm host}$, $p_{\rm IGM}$ or both. The cosmological mean DM-redshift relation, Galactic foreground treatment, observable definitions and catalogue selection remain unchanged. All free parameters of each complete candidate are refitted.

\subsection{Multi-agent framework and likelihood search}
\label{subsec:tree}

Figure~\ref{fig:workflow} shows how the agents work together. One new distribution is proposed and reviewed at each iteration. After review and any revision, each executable candidate is fitted to the catalogue and the resulting scores guide the choice of parent model for the next iteration.

Retrieval-augmented generation (RAG) \cite{DBLP:conf/nips/LewisPPPKGKLYR020} supplies published equations and observations for the component under study, giving priority to relevant sources not yet used. A knowledge graph \cite{DBLP:journals/csur/HoganBCdMGKGNNN21} links a physical statement to its source passage and page, the host or IGM component it concerns, and the quantities, units and conditions entering it. We used \texttt{DeepSeek-V4.1-Flash-1017} as the proposal agent and \texttt{gpt-6.2-sol} as the physics-review agent.

The proposal agent uses the retrieved passages, the parent model and summaries of earlier candidates to propose an equation and define its parameters. Each proposal states the physical question, the mechanism represented by the equation and its expected effect on the DM-redshift relation. Host and IGM updates alternate. Each iteration changes one distribution and inherits the other from its parent, so a descendant can eventually contain changes to both.

The physics-review agent examines the modified distribution before its catalogue fit. It checks whether the equation has the proposed physical behaviour, the parameters have the stated meanings, and the cited literature supports the physical premise. It asks the proposal agent to revise inconsistencies. Executable proposals then enter numerical evaluation with their review status recorded.

We normalize the proposed densities, check that all parameters are defined and that the densities can be evaluated over their domain, and use symbolic rewrite rules to identify repeated expressions. We then refit all free parameters of the complete likelihood. The search tree records each candidate and its parent, so the agents can return to an earlier model or build on a recent improvement.

When possible, we exclude parents whose most recent update was to the component being modified. Among eligible parents, we select the model with the lowest Bayesian information criterion (BIC), breaking ties in favour of the higher fitted likelihood. Separately, we identify the Pareto front by favouring higher fitted likelihood, lower BIC and a higher physical-review score. The review agent rates four criteria on a scale from 0 to 4 and sums the ratings. These criteria are support for the physical premise in the cited literature, consistency between the proposed mechanism and the equation, interpretability of the parameters, and novelty relative to the parent model. We retain a candidate on the Pareto front if no other candidate is at least as good on all three criteria and strictly better on one.

We evaluated 300 candidates on the observed catalogue, counting each scored proposal as one generation. For the evidence comparison we selected the candidate with the lowest BIC overall, the joint host-IGM candidate with the lowest BIC, and the lowest-BIC candidate marked ready for evaluation by the physics-review agent. We fixed the equations and priors of these three candidates and the two references before nested sampling.

\subsection{Model evaluation and validation}
\label{subsec:evaluation}

We compare the fit improvement against the number of additional free parameters. Computing an evidence integral for every proposed likelihood would require integration over the prior at every iteration. We therefore use BIC during the search, which requires only a point fit. Once a deterministic coordinate fit gives $\widehat{\mathcal L}_M$, the criterion requires only the fitted score $D_M=-2\ln\widehat{\mathcal L}_M$ and a parameter-count penalty \cite{Liddle:2007fy},
\begin{equation}
 \mathrm{BIC}_M=-2\ln\widehat{\mathcal L}_M+k_M\ln N,
 \label{eq:bic}
\end{equation}
where $k_M$ is the number of free parameters and $N=120$ for the observed catalogue. For regular models in the large-sample limit, a BIC difference approximates $-2$ times the log Bayes factor \cite{Schwarz:1978tpv}.

For the final comparison, we fix the models and their priors and integrate the likelihood to obtain the evidence,
\begin{equation}
 \ln Z_M=\ln\int \mathcal L_M(\bm\theta_M)\,
 \pi_M(\bm\theta_M)\,\mathrm{d}\bm\theta_M.
 \label{eq:evidence}
\end{equation}

The Bayes factor $B_{12}=Z_1/Z_2$ compares the support for the two models after averaging over their respective parameter priors \cite{Trotta:2008qt}. We compute this integral and the parameter posteriors with \texttt{dynesty} through \texttt{bilby} \cite{Skilling:2006gxv,Ashton:2018jfp,Speagle:2019ivv,Ashton:2022grj}, using 1000 live points and a stopping tolerance of 0.05 in the estimated remaining log-evidence increment. All five fits use the same 120 observed bursts and the priors in Table~\ref{tab:priors}.

Posterior predictive checks test how each fitted likelihood describes the observed DM distribution. The posterior predictive density averages the conditional DM density over the parameter posterior,
\begin{align}
 p_M(\mathrm{DM}_{\rm E}^{\rm rep}|z,\mathcal D)
 &=\int p_M(\mathrm{DM}_{\rm E}^{\rm rep}|z,\bm\theta_M)\nonumber\\
 &\quad\times p(\bm\theta_M|\mathcal D,M)\,
 \mathrm d\bm\theta_M,
 \label{eq:posterior_predictive}
\end{align}
where $\mathcal D$ is the observed catalogue. For each model we draw 1000 sets of posterior parameters. At each draw we generate a host, IGM and Galactic halo contribution at every observed redshift and combine them using Eq.~(\ref{eq:dm_decomposition}). We compare the observed and replicated catalogues using eight summaries: the median excess DM in each redshift quartile, the 10th and 90th percentiles of excess DM, its maximum and its rank correlation with redshift.

To test whether the search can recover features of a known model from total excess DM, we generate one catalogue of 120 bursts for each of three representative models. We use the observed redshifts and fix each model's parameters to the values fitted to the observed catalogue. At each redshift, we draw the host, IGM and Galactic halo contributions from their respective distributions without adding measurement noise. We run a multi-agent blind search on each catalogue and repeat the search on one of them using the proposal agent alone to assess the role of physical review. Each search is limited to 200 scored proposals and stops early if a proposal matches the full structure of the generating model. We compare the proposed equations with the generating equation. We also refit the generating model to the search catalogue with the same point-fitting procedure and compare its BIC with the lowest BIC found in the search.

To speed up repeated fits, we tabulate the component densities and the cosmological integral in advance. The convolutions use trapezoidal quadrature on 2400 linear observer-frame DM points from $1$ to $7000\,\mathrm{pc\,cm^{-3}}$, with 60 halo points from $30$ to $100\,\mathrm{pc\,cm^{-3}}$. We normalize generic IGM kernels and rescale their means to one on 512 logarithmic ratio points from $10^{-5}$ to $10^5$, then interpolate to the physical DM grid and normalize there. We interpolate in log space if ordinary interpolation underflows across the grid. The cosmological integral is tabulated on a $128\times64$ grid in $\Omega_{\rm m}$ and $H_0$ with 64 quadrature nodes. The coordinate search starts at the midpoint of each parameter range, with eight refinement passes and an initial step of 0.15 times its width.

\section{Results and discussion}
\label{sec:results}

\subsection{Likelihood search on the observed catalogue}
\label{subsec:production_search}

\begin{figure*}[!tbp]
\centering
\includegraphics[width=0.9\textwidth]{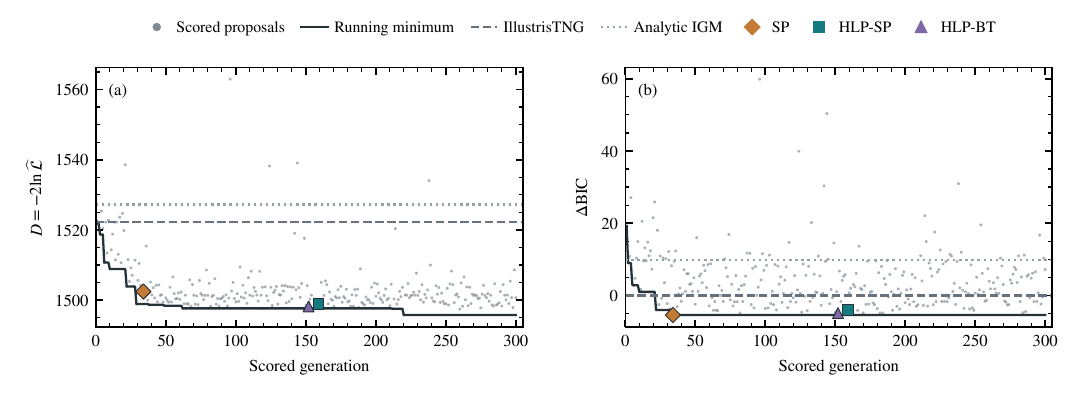}
\caption{Fit and parameter penalty across 300 generations of the FRB likelihood search. Each point is one candidate. Panels (a) and (b) give $D=-2\ln\widehat{\mathcal L}$ and the BIC difference from IllustrisTNG, respectively. Solid curves trace the lowest score reached so far. Horizontal dashed and dotted lines denote the IllustrisTNG and analytic IGM references. The orange diamond, teal square and purple triangle mark SP, HLP-SP and HLP-BT, respectively.}
\label{fig:evolution}
\end{figure*}

Figure~\ref{fig:evolution} shows how the catalogue fit and BIC change over the 300 proposals. The first 50 proposals account for about 90\% of the eventual decrease in $D$. An IGM model with different widths on the two sides of the peak in log DM already lowers BIC below IllustrisTNG. The smooth, redshift-dependent alternative at generation 34 gives the lowest BIC, $\Delta\mathrm{BIC}=-5.40$, with the same number of parameters and the same reference host. The lowest $D$ is reached by a two-state IGM mixture, but its extra parameters prevent it from improving on the BIC of generation 34. Moreover, as the mixing weight approaches 0 or 1, both states reduce to the same lognormal after mean rescaling and predict the same DM distribution. Accounting for parameter count, generation 34 modifies only the IGM distribution and achieves the best balance between fit and complexity in the search.

Holding the IGM equation of generation 34 fixed isolates the two changes to the host factor. The second lognormal component of generation 49 lowers $D$ by $0.57$ relative to the single asymmetric host of generation 159, using two more parameters. With the same IGM form, changing the shape of a single host distribution gives nearly as good a fit as adding a second component.

Generation 152 retains the asymmetric host form and introduces a bounded IGM correction, allowing comparison of two descriptions of IGM asymmetry. We retain three models. SP applies the softplus correction only to the IGM. HLP-SP adds an adjustable exponent on the high side of the log host DM distribution. HLP-BT uses the same host form with a bounded IGM tilt. The abbreviations follow the softplus, host log-power and bounded tilt terms in the proposals. SP and HLP-SP isolate the change to the host, while HLP-SP and HLP-BT compare the two IGM corrections at the same host functional form.

\subsection{Candidate models}
\label{subsec:shortlist}

We describe the literature that motivated these three candidates and the changes the LLM made to the reference or parent equations. Studies of host environments and intergalactic sightlines provide the broader physical context \cite{Fong:2021xxj,Xu:2021qdn,Eftekhari:2024bmi}. Appendix~\ref{app:agent_records} gives the candidate equations, the original proposal questions and excerpts from the reviews.

\subsubsection{SP: Softplus IGM correction}
Reference~\cite{Shull:2017eow} showed that filaments and voids in a structured IGM give different electron columns along different sightlines. The LLM used that premise to propose a smooth asymmetric correction to a Gaussian core in log IGM DM, with a common redshift dependence for the width and correction amplitude. The host stays lognormal. For a positive auxiliary ratio $v$, define $y=\ln v/s(z)$ and
\begin{equation}
 g(z)=(1+z)^{-\alpha_{\rm I}},\quad
 s(z)=\sigma_{\rm I}g(z),\quad a(z)=\eta_{\rm I}g(z).
 \label{eq:igm_scales}
\end{equation}
The auxiliary density is
\begin{equation}
 \widetilde q_{\rm S}(v|z)\propto\frac{1}{v}
 \exp\!\left[-\frac{y^2}{2}+a(z)\ln(1+e^y)\right].
 \label{eq:igm_softplus}
\end{equation}
The factor $1/v$ converts a density in log ratio to one in ratio. The softplus term $\ln(1+e^y)$ grows nearly linearly at large positive $y$ and tends smoothly to zero as $y$ tends to minus infinity. It therefore increases the relative weight of large IGM ratios before rescaling the mean. At $\eta_{\rm I}=0$ the density is lognormal. For $\alpha_{\rm I}>0$ the core width and correction amplitude decrease with redshift.

We normalize $\widetilde q$ and set $m(z)=\int v\widetilde q(v|z)\,\mathrm dv$. The physical ratio $u=\mathrm{DM}_{\rm IGM}/\langle\mathrm{DM}_{\rm IGM}\rangle$ then has density
\begin{equation}
 q(u|z)=m(z)\widetilde q\bigl(m(z)u|z\bigr).
 \label{eq:igm_rescaling}
\end{equation}
This rescaling enforces a unit mean for $u$. The cosmological mean relation sets the dimensional IGM scale.

\subsubsection{HLP-SP: Asymmetric host with softplus IGM}
The second candidate retains the IGM density in Eq.~(\ref{eq:igm_softplus}). In the FIRE-2 simulations in Ref.~\cite{Orr:2024ucd}, changing the viewing angle changes the length of the path through ionized gas in the host. This motivated the LLM to change the shape above the host DM scale without adding a second population. Its source-frame density is
\begin{align}
 t&=\frac{\ln(x/\mu_{\rm h})}{\sigma_{\rm h}},\qquad x=\mathrm{DM}_{\rm host},\nonumber\\
 p_{\rm H}(x)&\propto\frac{1}{x\sigma_{\rm h}}
 \exp\!\left[-\frac{\min(t,0)^2}{2}
             -\frac{\max(t,0)^{p_{\rm h}}}{p_{\rm h}}\right].
 \label{eq:host_split}
\end{align}
HLP-SP contains SP as a special case. At $p_{\rm h}=2$ the host is lognormal and the IGM is unchanged. Away from this value, the exponent modifies the entire branch above $\mu_{\rm h}$. Compared with a lognormal at the same scale and width, the far upper wing decays faster for $p_{\rm h}>2$ and more slowly for $p_{\rm h}<2$. The data can therefore test whether the upper host tail falls off faster or more slowly.

\subsubsection{HLP-BT: Asymmetric host with bounded IGM correction}
The third candidate combines the host density in Eq.~(\ref{eq:host_split}), likewise motivated by Ref.~\cite{Orr:2024ucd}, with a different description of the sightline fluctuations discussed in Ref.~\cite{Shull:2017eow}. Here the LLM replaces the softplus correction by a bounded odd function. It changes the relative weight on either side of the Gaussian log-ratio core without letting the correction grow in either tail,
\begin{equation}
 \widetilde q_{\rm B}(v|z)\propto\frac{1}{v}
 \exp\!\left[-\frac{y^2}{2}
   +a(z)\left(\tanh y+\tfrac12\tanh^3y\right)\right].
 \label{eq:igm_bounded}
\end{equation}
The correction tends to $\pm3a(z)/2$, leaving the quadratic term dominant in both tails. The odd term changes the relative weights on the two sides and gives an asymmetric IGM ratio distribution. We rescale it to unit mean with Eq.~(\ref{eq:igm_rescaling}) and convolve it with the host and Galactic halo distributions to predict the excess DM.

\subsection{Model fits and comparison}
\label{subsec:evidence_results}

\begin{table*}[t]
\caption{Uniform priors for the model parameters. $H_0$ is in $\mathrm{km\,s^{-1}\,Mpc^{-1}}$ and $\mu_{\rm h}$ is in $\mathrm{pc\,cm^{-3}}$. All other parameters are dimensionless.}
\label{tab:priors}
\centering\small\renewcommand{\arraystretch}{1.2}
\begin{tabular}{@{}lllc@{}}
\hline\hline
\textbf{Parameter} & \textbf{Symbol} & \textbf{Models} & \textbf{Prior range}\\\hline
Matter density fraction & $\Omega_{\rm m}$ & All five & $[0.28,0.35]$\\
Baryon density fraction & $\Omega_{\rm b}$ & All five & $[0.01,0.10]$\\
Hubble constant & $H_0$ & All five & $[20,140]$\\
IGM baryon fraction & $f_{\rm IGM}$ & All five & $[0.84,0.96]$\\
Source-frame host DM scale & $\mu_{\rm h}$ & All five & $[20,200]$\\
Logarithmic host width & $\sigma_{\rm h}$ & All five & $[0.2,2.0]$\\
\addlinespace[2pt]
IGM scatter amplitude & $F_{\rm sc}$ & Analytic IGM & $[0.011,0.5]$\\
\addlinespace[2pt]
IGM core width & $\sigma_{\rm I}$ & SP, HLP-SP, HLP-BT & $[0.05,1.0]$\\
IGM asymmetry amplitude & $\eta_{\rm I}$ & SP, HLP-SP, HLP-BT & $[0,2]$\\
Redshift exponent & $\alpha_{\rm I}$ & SP, HLP-SP, HLP-BT & $[0,2]$\\
\addlinespace[2pt]
Upper host exponent & $p_{\rm h}$ & HLP-SP & $[1.1,4]$\\
Upper host exponent & $p_{\rm h}$ & HLP-BT & $[1.2,4]$\\
\hline\hline
\end{tabular}
\end{table*}

After the search, we fix the candidate equations and integrate each likelihood over its prior to obtain its Bayesian evidence. Table~\ref{tab:priors} lists the priors used to compute the evidence. The common parameters have the same priors in all five models. The ranges of $\eta_{\rm I}$ and $\alpha_{\rm I}$ include the limits of zero asymmetry and no redshift evolution, respectively. Both ranges for $p_{\rm h}$ include the lognormal limit and allow either a faster or a slower decay at large host DM.

\begin{table*}[htbp]
\caption{Search scores and Bayesian evidence from the 120-FRB catalogue. $D$ is evaluated at the search point estimate, and $k$ counts fitted parameters. Both differences are relative to the IllustrisTNG reference. Log-evidence errors are numerical estimates from nested sampling, propagated in quadrature for differences.}
\label{tab:shortlist_metrics}
\centering\small\setlength{\tabcolsep}{8pt}\renewcommand{\arraystretch}{1.35}
\begin{tabular}{@{}lrrrrr@{}}
\hline\hline
Model & $k$ & $D$ & $\Delta\mathrm{BIC}$ & $\ln Z$ & $\Delta\ln Z$\\\hline
IllustrisTNG reference & 6 & 1522.224 & $0$ & $-767.78\pm0.08$ & $0$\\
Analytic IGM reference & 7 & 1527.215 & $+9.778$ & $-770.01\pm0.09$ & $-2.23\pm0.12$\\
\addlinespace[2pt]
SP & 9 & 1502.465 & $-5.396$ & $-760.10\pm0.10$ & $+7.69\pm0.13$\\
HLP-SP & 10 & 1498.981 & $-4.093$ & $-759.11\pm0.10$ & $+8.68\pm0.13$\\
HLP-BT & 10 & 1498.222 & $-4.852$ & $-759.19\pm0.10$ & $+8.59\pm0.13$\\
\hline\hline
\end{tabular}
\end{table*}

Table~\ref{tab:shortlist_metrics} compares the five likelihoods. Keeping the lognormal host while replacing the IllustrisTNG IGM density increases $\ln Z$ by $7.69\pm0.13$. Keeping that new IGM equation and allowing host asymmetry adds $0.99\pm0.14$. The first comparison tests how intergalactic DM fluctuates around the common functional form of the mean DM-redshift relation. The two joint models differ by only $0.09\pm0.14$ in $\ln Z$ under the adopted priors, even though one IGM correction grows towards large log ratios and the other is bounded. The catalogue therefore gives considerably more support to changing the distribution of IGM fluctuations than to changing the host shape thereafter, and does not distinguish these two descriptions of IGM asymmetry.

Relative to SP, HLP-SP and HLP-BT each add one host shape parameter and lower the search-stage $D$ by $3.48$ and $4.24$, respectively. Both gains fall below the single-parameter BIC penalty of $4.79$, so BIC favours SP during the search. After integrating over the priors, however, the two joint models gain $0.99$ and $0.90$ in log evidence over SP, giving modest support to the additional host parameter. We adopt Bayesian evidence for the final model comparison.

\subsection{Dispersion measure predictions and their physical implications}
\label{subsec:physical_validation_results}

\begin{figure*}[!tbp]
\centering
\includegraphics[width=\textwidth]{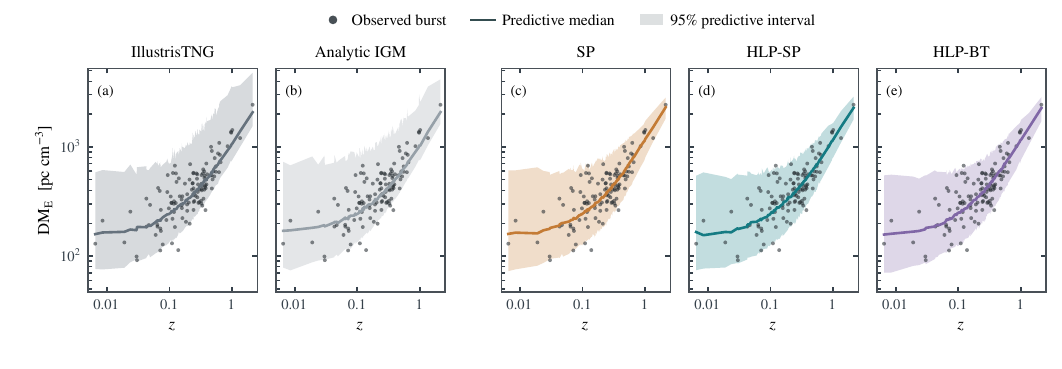}
\caption{Excess dispersion measure at the observed FRB redshifts. Panels (a)-(e) show IllustrisTNG, the analytic IGM reference, SP, HLP-SP and HLP-BT, respectively. The points are the same 120 observed bursts in every panel. At each redshift the curve is the median for a single burst and the band is its central 95\% posterior predictive interval.}
\label{fig:posterior_predictive}
\end{figure*}

Figure~\ref{fig:posterior_predictive} compares the excess DM of the 120 bursts with the predictions at their observed redshifts. The median rises with redshift in all five models. All bursts outside the central 95\% predictive interval of either reference lie on its low-DM side, with three for IllustrisTNG and seven for the analytic IGM reference. For SP, HLP-SP and HLP-BT, the counts below and above are $(5,1)$, $(3,1)$ and $(4,1)$, respectively. Out-of-interval bursts are thus less concentrated on the low-DM side for the candidates, reflecting a change in the probabilities assigned to the high-DM tail. Coverage counts remain comparable across the models. We next compare their conditional spread and components at matched redshift.

\begin{figure*}[!tbp]
\centering
\includegraphics[width=0.95\textwidth]{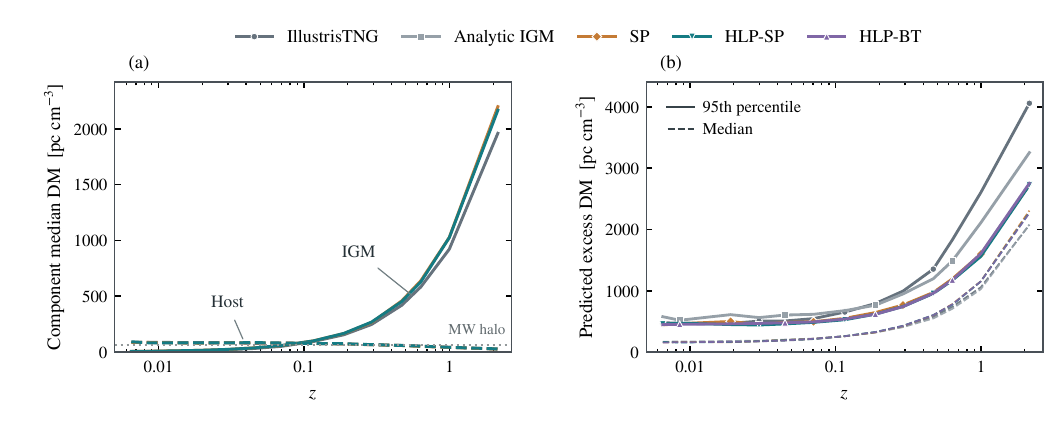}
\caption{Posterior predictions for the DM components and total excess DM. (a) IGM (solid) and observer-frame host (dashed) medians for IllustrisTNG, SP and HLP-SP. The grey dotted line denotes the median halo contribution from IllustrisTNG. (b) Excess DM predicted for an individual burst at fixed redshift. Solid and thin dashed curves give the 95th percentile and median, respectively, for all five models. Curves connect medians of the corresponding predictive statistics in logarithmic redshift bins.}
\label{fig:component_decomposition}
\end{figure*}

Figure~\ref{fig:component_decomposition}(a) shows the predicted DM components for IllustrisTNG, SP and HLP-SP. The median host contributions are similar and decline overall with the $(1+z)^{-1}$ projection into the observer frame. The IGM contribution grows with path length and dominates at higher redshift. It accounts for most of the separation between the models there, making higher-redshift bursts better probes of the candidate IGM distributions. For individual bursts, observations of the foreground and host can also help locate the source of the DM. FRB 20190714A and FRB 20210117A have similar redshifts, but intervening galaxy haloes account for an estimated two thirds of the former's DM excess above the mean relation and little of the latter's. The host or source environment is a more likely origin of the additional DM in FRB 20210117A \cite{Simha:2023suv,Bhandari:2022ton}. A complementary approach compares the DM of bursts whose sightlines pass through foreground galaxy groups with that of bursts on sightlines that do not \cite{Wang:2026yuf}.

Figure~\ref{fig:component_decomposition}(b) compares the predictive median and 95th percentile of excess DM at fixed redshift. At higher redshift, the candidate medians lie slightly above the references and close to one another. The 95th percentiles separate the two references from each other and more clearly from the candidates. Taking the difference between the 95th percentile and the median as a measure of the upper-side spread, we find narrower distributions for the three candidates than for IllustrisTNG. The reductions are about $120$-$145\,\mathrm{pc\,cm^{-3}}$ at the 74 burst redshifts below $0.3$, about $380$-$430\,\mathrm{pc\,cm^{-3}}$ at the 40 redshifts in $0.3\leq z<0.7$, and over $1000\,\mathrm{pc\,cm^{-3}}$ at the six redshifts with $z\geq0.7$. These values are medians of the event-by-event differences in each redshift range. The changes on the lower side are much smaller. Taken together, these redshift-binned differences show that the candidate and reference models diverge most strongly in the high-DM tails of the predicted distributions at high redshift, making high-redshift events the most informative probes for distinguishing between DM distributions. This complements Ref.~\cite{Sun:2026kbe}, where individual high-redshift bursts were found to drive a larger posterior response in cosmological parameter inference, whereas here they provide the clearest leverage for model discrimination.

FRB 20220610A illustrates the kind of burst that the candidates can accommodate despite their narrower upper tails. Its redshift is $z=1.016$~\cite{Ryder:2022qpg}, and its excess DM after subtraction of the Galactic disk contribution is $1427\,\mathrm{pc\,cm^{-3}}$. It lies above all five predictive medians at this redshift, and below the candidates' 95th percentiles of $1578$-$1635\,\mathrm{pc\,cm^{-3}}$. The corresponding values for the two references are $2695$ and $2060\,\mathrm{pc\,cm^{-3}}$. With more localized bursts at high redshift, the fraction of events with large DM in a given redshift range can test the predicted tails.

The inferred host exponents are $p_{\rm h}=3.33^{+0.48}_{-0.73}$ for HLP-SP and $3.35^{+0.47}_{-0.69}$ for HLP-BT, with central 68\% credible intervals. Compared with a lognormal at the same $\mu_{\rm h}$ and $\sigma_{\rm h}$, these exponents suppress the far upper tail. Host geometry and ionized-gas content change the electron column along a sightline \cite{Tendulkar:2020npy,Niu:2021bnl,KochOcker:2022ook,Caleb:2023atr}, motivating an asymmetric host distribution. In the joint fit, however, IGM fluctuations can also explain large DMs, and different combinations of the host, IGM and Galactic halo contributions can yield similar totals. This explains why the fit favours a lighter host tail than initially proposed, as the exponent reflects the host distribution inferred under the adopted IGM model.

For the IGM-only candidate, $\alpha_{\rm I}=1.60^{+0.28}_{-0.40}$ within the adopted range $[0,2]$. A narrower log-ratio core at higher redshift is consistent with averaging over successive structures along longer paths \cite{McQuinn:2013tmc,Shull:2017eow,Khrykin:2024lmd}. The absolute IGM DM also contains the growing cosmological mean. Foreground structures measured along individual sightlines can help distinguish the origin of these fluctuations \cite{Shin:2024ezg,Hussaini:2025leu}.

\begin{figure*}[!tbp]
\centering
\includegraphics[width=0.95\textwidth]{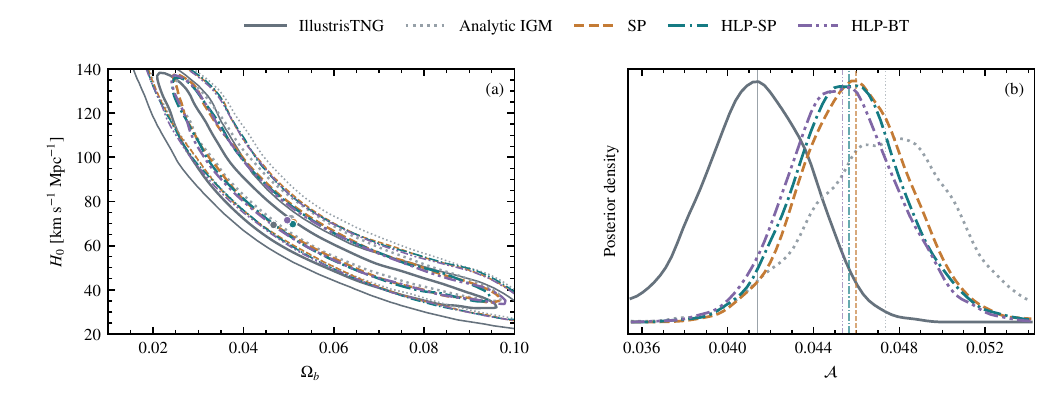}
\caption{Cosmological parameter degeneracy and the normalization of the mean DM-redshift relation for the two reference models and three LLM candidates. In (a), contours enclose approximately 68\% and 95\% of the joint posterior in $\Omega_{\rm b}$ and $H_0$, and the points mark the marginal medians. In (b), curves show the marginal posterior density of $\mathcal A=\Omega_{\rm b} h_{70}f_{\rm IGM}$, and vertical lines mark the medians.}
\label{fig:cosmology_joint}
\end{figure*}

Changing the DM likelihood has little effect on the marginalized constraints for individual cosmological parameters from FRB data alone. Although the median $\Omega_{\rm b}$ shifts from $0.0467$ for IllustrisTNG to $0.0497$-$0.0511$ for the candidates, the credible intervals for $\Omega_{\rm b}$, $H_0$ and $\Omega_{\rm m}$ remain consistent and overlap substantially across all models. This insensitivity arises from the strong degeneracy between $\Omega_{\rm b}$ and $H_0$ shown by the elongated contours in Fig.~\ref{fig:cosmology_joint}(a), where a higher $H_0$ compensates for a lower $\Omega_{\rm b}$ with a correlation coefficient of about $-0.93$. FRBs constrain more directly the combination that normalizes the mean DM-redshift relation \cite{Macquart:2020lln,James:2022dcx,Wei:2018cgd},
\begin{equation}
 \mathcal A=\Omega_{\rm b} h_{70}f_{\rm IGM},\qquad
 h_{70}=\frac{H_0}{70\,\mathrm{km\,s^{-1}\,Mpc^{-1}}}.
 \label{eq:mean_dm_amplitude}
\end{equation}

The IllustrisTNG reference gives $\mathcal A=0.04138^{+0.00242}_{-0.00250}$. The SP, HLP-SP and HLP-BT medians are $0.04598$, $0.04566$ and $0.04535$, higher by $11.1\%$, $10.3\%$ and $9.6\%$, respectively. The analytic reference gives a median of $0.04735$. At fixed cosmological parameters the IGM ratio has unit mean, but changing its scatter changes the relative likelihood of DMs near the centre and in the tails. The fit can then favour a different value of $\mathcal A$. If external $H_0$ measurements break the $\Omega_{\rm b}$-$H_0$ degeneracy, this shift in $\mathcal A$ can directly affect the inferred baryon abundance. An independently calibrated FRB energy distribution offers another way to separate the effects of expansion and diffuse baryon density \cite{Liu:2026qez}.

\subsection{Validation on simulated catalogues}
\label{subsec:structure_recovery_results}

To assess the reliability of the search and the role of physical review, we perform two tests. The first asks whether a blind search can recover characteristic features of the host or IGM distributions from catalogues generated by three known models. The second compares searches with and without physical review on the same simulated HLP-SP catalogue.

In the multi-agent blind searches on catalogues from the three generating models, the proposals reproduced several features that control DM fluctuations. On the SP catalogue, generation 144 couples the softplus amplitude and the IGM core width to the same redshift factor, as in the generating model, while allowing the exponent of the core to vary. On the HLP-SP catalogue, generation 120 combines a quadratic term on the low-DM side of the host distribution, a free exponent on the high-DM side and a redshift-dependent softplus term for the IGM. On the HLP-BT catalogue, generation 150 reweights the two sides of the IGM log-ratio distribution with a bounded odd function, here a single hyperbolic tangent. In these blind tests, the search consistently reproduces the core physical mechanisms governing the host tail and IGM asymmetry, showing that the recovery of these physical features is robust across the three generating models tested.

Table~\ref{tab:extended_recovery} compares the lowest-BIC candidate from each search with the refitted generating model on the same simulated catalogue. In all four runs, the search identifies a model with a BIC lower than that of the generating model by $2.50$ to $7.64$, confirming that the framework can locate models preferred by BIC. The algebraic differences from the exact generating equations reflect the finite-sample nature of the simulated data. Each 120-burst catalogue is a single stochastic realization drawn from the underlying theory, so statistical sampling fluctuations inevitably produce slight deviations from the parent distribution. On such a finite realization, a closely related parameterization can match the realized data more closely or more parsimoniously than the generating formula itself. Despite sampling fluctuations, the recovered equations retain key features of the generating models. The recovery of these features provides a test of what physical information the search extracts from the data, beyond the improvement in BIC on a particular catalogue.

\begin{table}[htbp]
\caption{Comparison with the generating models on the simulated search catalogues. The HLP-SP searches use the same catalogue. $D=-2\ln\widehat{\mathcal L}$ is evaluated at the fitted parameter values. Subscripts $\mathrm{gen}$ and $\mathrm{sel}$ denote the refitted generating model and the lowest-BIC candidate, respectively. $\Delta\mathrm{BIC}=\mathrm{BIC}_{\rm sel}-\mathrm{BIC}_{\rm gen}$.}
\label{tab:extended_recovery}
\centering\footnotesize\setlength{\tabcolsep}{2pt}\renewcommand{\arraystretch}{1.35}
\begin{tabular}{@{}lcrrrrr@{}}
\hline\hline
Model & Agents & $D_{\rm gen}$ & $D_{\rm sel}$ & $\mathrm{BIC}_{\rm gen}$ & $\mathrm{BIC}_{\rm sel}$ & $\Delta\mathrm{BIC}$\\\hline
SP & Two & 1491.258 & 1502.464 & 1534.345 & 1531.189 & $-3.16$\\
HLP-SP & One & 1476.846 & 1474.349 & 1524.721 & 1522.224 & $-2.50$\\
HLP-SP & Two & 1476.846 & 1469.207 & 1524.721 & 1517.082 & $-7.64$\\
HLP-BT & Two & 1509.320 & 1506.730 & 1557.195 & 1554.605 & $-2.59$\\
\hline\hline
\end{tabular}
\end{table}

On the same HLP-SP catalogue, the proposer-only search selects a model that retains the reference lognormal host and modifies only the IGM distribution, with a BIC $2.50$ lower than that of the generating model. Adding physical review lowers BIC by a further $5.14$ and recovers both the upper-side host exponent and the IGM asymmetry of the generating model. Because only the total DM is observed, a search driven purely by BIC can absorb variations in the host tail into IGM adjustments and leave the host factor unchanged. The physical review agent checks whether the proposed equation produces the intended effect in the modified component and requests a revision when it does not. Therefore, this physical constraint helps distinguish the host and IGM contributions and guides the search to recover both physical mechanisms while improving the fit.

\section{Conclusion}
\label{sec:conclusion}

We apply LLM-assisted equation discovery to the construction of FRB likelihoods. One agent draws on physical mechanisms discussed in the literature to propose distributions for the host or IGM contribution. The other checks the dimensions, limits, and consistency with the physical interpretation and suggests revisions. We fit the candidates that pass the numerical checks to 120 localized bursts and use Bayesian evidence and posterior predictions to assess the retained models. The framework extends the modelling of DM contributions from fitting parameters in prescribed equations to exploring the functional forms of the distributions themselves.

For the 120 observed FRBs, most of the evidence gain came from the intergalactic distribution. Replacing the IllustrisTNG IGM distribution with a redshift-dependent asymmetric form raised $\ln Z$ by $7.69\pm0.13$, and changing the host distribution as well added $0.99\pm0.14$ for the same IGM form. Both joint models favour a faster decrease at very high host DM than a lognormal with the same scale and width, and both predict similar upper-side spread in excess DM at fixed redshift. The credible intervals for individual cosmological parameters overlap substantially across models, yet the three candidates raise the inferred normalization of the mean DM-redshift relation by 9.6-11.1\% relative to IllustrisTNG. How the fluctuations are distributed therefore matters for a baryon census even at fixed functional form of the mean relation.

Future searches could model the joint dependence of dispersion measures on host properties and the distribution of foreground galaxies \cite{Driessen:2023lxj,Cassanelli:2023hvg,Zhu:2022mzv,Anna-Thomas:2025zao,Horowicz:2025rhc}. Models with similar DM-redshift predictions may respond differently to host inclination or foreground density. More localized bursts and independent environmental measurements can test those differences while accounting for survey selection \cite{James:2021oep,Petroff:2021wug,Jahns-Schindler:2023wnz,Qiang:2021bwb,Cheng:2025juc,Hashimoto:2020acj,Zhang:2021kdu,Qiang:2021ljr} and uncertainties in the Galactic foreground. In this way, pairing LLM-assisted equation discovery with physical review enables FRB cosmology to develop and test physical models directly from observations, strengthening the foundation of fast radio bursts as a precision probe of the Universe.

\section*{Data availability}
The observed data are taken from Table~4 of Ref.~\cite{Zhang:2026axl}. The analysis table, simulated catalogues and figure source data are available from the corresponding author upon reasonable request and will be deposited in a versioned public repository upon acceptance.

\begin{acknowledgments}
This work was supported by the National Natural Science Foundation of China (Grants Nos. 12533001, 12575049, 12473001, 12405076, and 12547104), the National SKA Program of China (Grants Nos. 2022SKA0110200 and 2022SKA0110203), the China Manned Space Program (Grant No. CMS-CSST-2025-A02), and the Programme of Introducing Talents of Discipline to Universities (Grant No. B16009). OpenAI's ChatGPT and Codex [GPT-6.2 Astra] were used to improve the language of the manuscript, help cross-check algebraic calculations and derivations, and assist with code modification and numerical checks. The authors take full responsibility for the scientific content and conclusions of this work.
\end{acknowledgments}

\appendix
\section{Recorded candidate proposals and revisions}
\label{app:agent_records}

For each candidate, we summarize its physical motivation, executable equation, parameters and proposed observational tests. The italic passages quote the proposal agent, and the passages in script quote the physical review agent. Each passage is taken verbatim from the recorded response. The equations are typeset in our notation, and the proposed observational signatures are hypotheses to be tested. Each proposal changes one factor of the likelihood. The implementation rescales the IGM kernel using Eq.~(\ref{eq:igm_rescaling}) and performs the convolution in Eq.~(\ref{eq:event_likelihood}).

\subsection{SP: Softplus IGM}

\textbf{Source and parent model. }Generation 34 changes only the IllustrisTNG IGM factor, retaining the lognormal host. Sightline fluctuations from the cosmic web in Ref.~\cite{Shull:2017eow} provide the physical motivation.

\textbf{Executable equation. }The initial and revised responses use the same auxiliary density, typeset in the notation of the main text:
\[
\widetilde q_{\rm S}(v|z)\propto
 \frac{\exp[-y^2/2+a(z)\ln(1+e^y)]}{v}.
\]
Here $y=\ln v/s(z)$, and $s(z)$ and $a(z)$ share the redshift factor in Eq.~(\ref{eq:igm_scales}). The review pointed out that the term does not independently broaden the low-ratio side and that the shared factor cancels out of the slope of the tilt with respect to $\ln v$ at large $v$. The revision retained the equation, interpreting it as a smooth reweighting rather than separate corrections for filaments and voids. The following excerpts give the revised question and review.

\textbf{Parameters and proposed checks. }The proposal introduces three parameters. The core log-width at $z=0$ is $\sigma_{\rm I}$, the correction amplitude is $\eta_{\rm I}$, and the common redshift exponent is $\alpha_{\rm I}$. The revised proposal assigns uniform ranges of $[0.05,1]$, $[0,2]$ and $[0,2]$, respectively. Setting $\eta_{\rm I}=0$ recovers a lognormal IGM distribution. At $\alpha_{\rm I}=0$, its shape has no explicit redshift evolution.

\textbf{Scientific question. }\textit{\textquotedblleft{}Does a redshift-scaled, smooth positive softplus tilt on the upper side of the IGM log-ratio core improve localized-FRB DMe residuals relative to a pure redshift-evolving lognormal with refit width and evolution?\textquotedblright{}}

\textbf{Physical motivation. }\textit{\textquotedblleft{}Shull \& Danforth motivate IGM DM fluctuations from ionized gas in Ly-alpha absorbers and cosmic-web filaments/voids.\textquotedblright{}}

\textbf{Proposed observational signal. }\textit{\textquotedblleft{}At fixed $z$, $q(u|z)$ reshapes DMe residuals only as propagated through the mean-rescaled convolution; any claimed q95, low-tail, skewness, kurtosis, or standardized-width change must be computed with sigma\_igm and alpha\_igm\_evo refit in the eta\_igm=0 model so width or evolution cannot mimic the shoulder.\textquotedblright{}}

\textbf{Review excerpt. }{\fontfamily{pzc}\fontseries{m}\fontshape{it}\selectfont \textquotedblleft{}Mean rescaling shifts the entire log-ratio distribution. Preferential reweighting before rescaling does not guarantee a larger upper quantile or an unchanged lower tail afterward.\textquotedblright{}}

\subsection{HLP-SP: Host log-power with softplus IGM}

\textbf{Source and parent model. }Generation 159 inherits the IGM factor of SP at generation 34. The FIRE-2 results in Ref.~\cite{Orr:2024ucd} motivate considering the effects of host inclination and ionized path length.

\textbf{Executable equation. }The proposal retains the quadratic term below the host scale and introduces an adjustable exponent above it. The initial and revised executable forms are the same:
\[
p_{\rm H}(x)\propto\frac{\exp[-\min(t,0)^2/2-\max(t,0)^{p_{\rm h}}/p_{\rm h}]}{x\sigma_{\rm h}}.
\]
Here $t=\ln(x/\mu_{\rm h})/\sigma_{\rm h}$ and $x=\mathrm{DM}_{\rm host}$. Setting $p_{\rm h}=2$ recovers the reference host, not the reference IGM. The review distinguished an unchanged unnormalized lower branch from unchanged probability on that branch. The revised response retained the equation and treated a heavier upper wing as a hypothesis, without asserting a fixed low quantile or a guaranteed change in skewness after convolution.

\textbf{Parameters and proposed checks. }The host scale and log-width are inherited. The only new parameter is the upper-side exponent $p_{\rm h}$, with proposed uniform range $[1.1,4]$. At the same scale and width, $1<p_{\rm h}<2$ gives a heavier far upper tail than the lognormal and $p_{\rm h}>2$ gives a lighter one. This is a hypothesis about the host tail. The host inclination of each burst is not fitted.

\textbf{Scientific question. }\textit{\textquotedblleft{}Does the source-frame host-galaxy DM distribution require a heavier-than-lognormal upper log-DM wing, as expected if inclination and chance ionized-gas intersections create variable host columns, while retaining the parent lognormal null?\textquotedblright{}}

\textbf{Physical motivation. }\textit{\textquotedblleft{}The FRB sightline crosses a host galaxy with a variable ionized path length; disk orientation and chance intersections with H II regions can produce a log-DM distribution with a Gaussian-like core plus a heavier far upper wing.\textquotedblright{}}

\textbf{Proposed observational signal. }\textit{\textquotedblleft{}The source-frame host factor has no explicit redshift evolution; any redshift pattern enters through the controller projection and convolution.\textquotedblright{}}

\textbf{Review excerpts. }{\fontfamily{pzc}\fontseries{m}\fontshape{it}\selectfont \textquotedblleft{}Away from exponent two, the upper branch changes immediately above x=mu\_host, not only in the far wing. Do not describe the model as preserving a two-sided Gaussian core.\textquotedblright{}} {\fontfamily{pzc}\fontseries{m}\fontshape{it}\selectfont \textquotedblleft{}The exact nesting claim applies to the host factor with all other factors held fixed; setting the host exponent to two does not also null an inherited IGM tilt.\textquotedblright{}}

\subsection{HLP-BT: Host log-power with bounded IGM tilt}

\textbf{Source and parent model. }Generation 152 inherits the asymmetric host of generation 63. The proposal adopts the cosmic-web motivation of Ref.~\cite{Shull:2017eow} but asks for an IGM correction that saturates in both tails.

\textbf{Initial and revised equations. }The initial proposal uses the bounded odd function $y/\sqrt{1+y^2}$:
\[
\widetilde q_{\rm B}^{(1)}(v|z)\propto
 \frac{\exp[-y^2/2+a(z)y/\sqrt{1+y^2}]}{v}.
\]
The review distinguished changing the relative weights on the two sides from producing positive centered skewness. The revision switched to a different bounded odd function, yielding the equation actually fitted:
\[
\widetilde q_{\rm B}(v|z)\propto
 \frac{\exp[-y^2/2+a(z)(\tanh y+\tfrac12\tanh^3 y)]}{v}.
\]
The reviewer also pointed out a missing Jacobian in the proposed contrast between the two sides. For the density with respect to $v$, before mean rescaling, the contrast is
\[
\ln\frac{\widetilde q_{\rm B}(v|z)}{\widetilde q_{\rm B}(1/v|z)}
 =2a(z)T(y)-2\ln v .
\]
Here $T(y)=\tanh y+\tfrac12\tanh^3y$ and $-2\ln v$ is the Jacobian contribution. We fit the revised executable kernel without imposing the proposed sign of the skewness.

\textbf{Parameters and proposed checks. }The revision adds no new parameters, retaining $\sigma_{\rm I}$, $\eta_{\rm I}$, $\alpha_{\rm I}$ and the inherited host exponent. Setting $\eta_{\rm I}=0$ recovers the lognormal IGM distribution. The proposal suggests comparing standardized residual quantiles and threshold exceedances after convolution, within redshift ranges. The quoted skewness prediction was subsequently challenged by the reviewer.

\textbf{Scientific question. }\textit{\textquotedblleft{}Can a single positive IGM DM-ratio density with a bounded odd tilt and shared redshift damping explain an asymmetric, redshift-conditioned DMe residual shape better than the matched eta\_igm=0 lognormal-core null?\textquotedblright{}}

\textbf{Physical motivation. }\textit{\textquotedblleft{}A single sightline IGM ratio is treated as a lognormal core arising from many additive structures, plus a bounded odd tilt motivated by anisotropic sampling of filaments versus voids.\textquotedblright{}}

\textbf{Proposed observational signal. }\textit{\textquotedblleft{}for small positive eta\_igm the leading log-space third moment is positive, and mean rescaling only translates log u.\textquotedblright{}}

\textbf{Review excerpts. }{\fontfamily{pzc}\fontseries{m}\fontshape{it}\selectfont \textquotedblleft{}The leading centered log-space third moment is negative for small positive tilt. A positive third moment about the original log origin can reflect a location shift and is not evidence of positive skewness.\textquotedblright{}} {\fontfamily{pzc}\fontseries{m}\fontshape{it}\selectfont \textquotedblleft{}The eta\_igm and alpha\_igm\_evo descriptions refer to a softplus, but the executable term is a bounded odd tanh polynomial.\textquotedblright{}}

\bibliography{paper}
\end{document}